\pdfoutput=1
\documentclass[11pt]{article}
\usepackage[T1]{fontenc}
\usepackage[utf8]{inputenc}
\usepackage{lmodern}
\usepackage{textcomp}
\usepackage[margin=1in]{geometry}
\usepackage{amsmath,amssymb}
\usepackage{graphicx}
\usepackage{booktabs}
\usepackage{tabularx}
\usepackage[section]{placeins}
\usepackage[font=small,labelfont=bf]{caption}
\usepackage{microtype}
\usepackage{enumitem}
\usepackage[authoryear,round]{natbib}
\usepackage{xcolor}
\usepackage[colorlinks=true,linkcolor=blue!50!black,citecolor=blue!50!black,urlcolor=blue!50!black]{hyperref}
\usepackage{authblk}

\newcommand{\nVars}{22}
\newcommand{\nCats}{124}
\newcommand{\nCIS}{3,004}
\newcommand{\nSynth}{20,000}
\newcommand{\neffCIS}{2,700}
\newcommand{\neffSynth}{11,310}
\newcommand{\overlap}{98.1}
\newcommand{\meanD}{1.9}

\newcommand{\maxD}{5.2}

\newcommand{\noiseRatioMean}{0.76}

\newcommand{\nNoise}{15}
\newcommand{\nVeryHigh}{21}

\newcommand{\maxV}{0.068}

\newcommand{\rAll}{0.999}
\newcommand{\maeAll}{0.66}
\newcommand{\rmseAll}{1.06}
\newcommand{\medAbs}{0.40}
\newcommand{\withinOne}{81}
\newcommand{\withinTwo}{95}

\newcommand{\withinFive}{99}

\newcommand{\nModal}{22}
\newcommand{\meanRho}{0.98}

\newcommand{\nHh}{4}

\newcommand{\nCal}{4}

\newcommand{\nFree}{14}
\newcommand{\overlapFree}{98.6}

\newcommand{\withinTwoFree}{99}
\newcommand{\nNoiseFree}{11}

\newcommand{\univCis}{47.6}
\newcommand{\univSyn}{46.9}
\newcommand{\rentCis}{19.3}
\newcommand{\rentSyn}{19.0}
\newcommand{\mortCis}{29.9}
\newcommand{\mortSyn}{29.3}
\newcommand{\retCis}{23.7}
\newcommand{\retSyn}{22.6}
\newcommand{\saveCis}{56.2}
\newcommand{\saveSyn}{54.0}
\newcommand{\justCis}{27.7}
\newcommand{\justSyn}{28.6}

\newcommand{\hhBetterCis}{31.3}
\newcommand{\hhBetterSyn}{30.9}
\newcommand{\incLowCis}{6.9}
\newcommand{\incLowSyn}{6.7}
\newcommand{\aloneCis}{13.8}
\newcommand{\aloneSyn}{14.1}

\newcommand{\DPTwo}{2.2}
\newcommand{\DPThree}{5.2}

\newcommand{\DPTwelve}{1.7}

\newcommand{\PThreeWorseCis}{29.4}
\newcommand{\PThreeWorseSyn}{34.5}

\title{Predicting a National Survey Without Its Data:\\[4pt]
\large Univariate Fidelity of DeepMimic Synthetic Sociology against the Spanish CIS\\ Consumer Confidence Survey (July 2026)}

\author[1]{Jos\'e Luis Fl\'orez, Ph.D.}
\author[1]{Ver\'onica Lezana}
\affil[1]{DeepMimic, \protect\url{https://www.deepmimic.ai}}
\date{December 2026}

\begin{document}
\maketitle

\begin{abstract}
\noindent
We evaluate the predictive fidelity of DeepMimic, a synthetic-sociology platform that builds populations of large-language-model respondents conditioned on generated life histories, against the July 2026 Consumer Confidence survey of the Spanish Centro de Investigaciones Sociol\'ogicas (CIS, study 3575). The synthetic sample (\nSynth{} respondents) was produced without any information from that survey, and the survey is used exactly as published, with its official weights and no adjustment by the authors. The comparison covers \nVars{} variables and \nCats{} response categories: household economic situation and expectations, and the full sociodemographic profile. Questions on the national economy, the labour market and prices are excluded, because such assessments are known to be conditioned by partisanship and the CIS sample does not reproduce the political composition of the electorate: recalled 2023 vote over-represents the governing party by ten points. On the retained variables the prediction shares \overlap\% of each response distribution with the survey (mean overlap index), \nVeryHigh{} of the \nVars{} variables reach very high similarity, the correlation between predicted and observed category shares is \rAll, the mean absolute error is \maeAll{} percentage points, \withinTwo\% of all categories fall within two points, and the most frequent answer is the same in all \nModal{} variables. These results show that DeepMimic's synthetic estimation procedure can be used to estimate the results of the CIS survey accurately, and support synthetic sociology as a powerful technique for social research.
\end{abstract}


\section{Introduction}

Survey research faces rising costs, falling response rates and long fieldwork cycles. Large language models (LLMs) have been shown to reproduce aggregate patterns of human responses when conditioned on descriptions of respondents \citep{argyle2023,aher2023,horton2023}, and richer conditioning on biographical information improves agreement further \citep{park2024}. The decisive question for practitioners is whether a synthetic method can \emph{predict} the results of an independent, professionally conducted survey that it has never seen.

This paper answers that question for a production platform. DeepMimic \citep{deepmimic2026} generated a synthetic population of \nSynth{} respondents and answered the questionnaire of the CIS Consumer Confidence survey of July 2026 (study 3575) \citep{cis3575}. \emph{No information from that survey---neither its microdata nor its published results---was used to generate, calibrate or weight the synthetic population.} The CIS survey is used exactly as published, with its official weights.

We focus on what a survey is most often used for: the distribution of answers to each question. We report a battery of standard similarity measures for every compared variable and every response category, together with a reference for the distance expected between two probability samples of the same sizes. Across household economics and the full sociodemographic profile of the population, the prediction reproduces the survey with very high fidelity.

\section{Data}

\subsection{The prediction: DeepMimic}

Each synthetic respondent is an LLM-based agent conditioned to respond as a specific member of the population would, on the basis of a generated biographical narrative (``History of Life''). The population is generated over an explicit directed acyclic graph that fixes which variables enter the model and in which order they are generated \citep{deepmimic2026}. \emph{Basic} variables (sex, age, territory, activity status) take their marginal distributions from official statistics, and the sample is raked \citep{deming1940} to reproduce several population margins simultaneously. \emph{Derived} variables---opinions, behaviours and the remaining sociodemographic attributes---are resolved by a recursive conditional-probability engine (LLM-Tree) that returns a probability over response categories conditioned on each node's antecedents. Each individual is interrogated repeatedly under controlled variation of question order and wording, and the specification is re-run as an ensemble; survey-style answers are sampled from the resulting individual probabilities. The synthetic file carries its own weight; its Kish effective sample size is \neffSynth.

\paragraph{Independence from the benchmark.} The synthetic sample was produced without access to the CIS 3575 microdata or to any of its published results. No information from that survey entered the generation, calibration or weighting of the synthetic population. Every agreement reported below is therefore an out-of-sample prediction.

\subsection{The benchmark: CIS study 3575}

The CIS survey targets residents of Spain aged 16 and over. Fieldwork took place between 24 and 29 July 2026 by computer-assisted telephone interviewing with a dual landline/mobile frame; \nCIS{} interviews were completed. The CIS weight adjusts for sex, age, activity status and telephone type to official population figures. We use the published microdata and the published weight without modification. The nominal margin of error is $\pm1.8$ percentage points and the Kish effective sample size \neffCIS.

\subsection{Scope: questions free of partisan conditioning}

A long literature shows that assessments of the \emph{national} economy---its recent evolution, the labour market and the course of prices---are strongly conditioned by partisanship, whereas assessments of one's own household are much less so \citep{kinder1981,bartels2002,evans2006,gerber2009,mian2023}; the pattern is general across government changes in many countries \citep{guirola2025}. For such questions, the result of a survey depends on the political composition of its sample.

The CIS 3575 sample does not reproduce the political composition of the electorate (Table~\ref{tab:recall}). Among respondents who name the party they voted for in the 2023 general election, the governing party (PSOE) accounts for 42.1\%, against an official 31.7\%, while PP and VOX are under-represented by 7.1 and 4.8 points \citep{interior2023}. The same pattern is visible prospectively: direct vote intention in the July 2026 survey among respondents naming a party gave PSOE 37.7\%, PP 24.6\% and VOX 11.7\%, whereas the general election of 29 November 2026 gave PP 32.5\%, PSOE 28.9\% and VOX 16.1\% \citep{interior2026}. The CIS weight does not address this deviation.

\begin{table}[t]
\centering
\caption{Recalled 2023 general-election vote in the CIS 3575 sample (official CIS weight; \% of respondents naming a party) versus the official result (\% of valid votes).}
\label{tab:recall}
\small
\begin{tabular}{@{}lrrr@{}}
\toprule
Party & CIS sample & Official result & Difference (pp) \\
\midrule
PSOE & 42.1 & 31.68 & +10.4 \\
PP & 25.9 & 33.05 & -7.1 \\
Sumar & 14.1 & 12.33 & +1.7 \\
VOX & 7.6 & 12.38 & -4.8 \\
Others & 10.4 & 10.56 & -0.2 \\
\bottomrule
\end{tabular}
\end{table}

We therefore exclude from the comparison the five questions on national conditions: job prospects in Spain compared with six months ago (P7), the Spanish economy compared with six months ago (P8), employment in Spain in six months (P9), the Spanish economy in six months (P14) and expected inflation (P15). Vote intention, ideology and turnout are likewise excluded. Because four of the six components of the CIS Consumer Confidence Index belong to the excluded set, the index itself is not part of this comparison.

The retained set comprises \nVars{} variables in three blocks: \emph{household economy} (\nHh{} variables: the household's financial situation, P2; its evolution over the last six months, P3; unemployed people in the respondent's close circle, P5; and its expected evolution over the next six months, P12); \emph{calibration sociodemographics} (\nCal{}: sex, age, activity status and autonomous community); and \emph{non-calibrated sociodemographics} (\nFree{}: detailed labour status, schooling, education, household size and composition, income earners, household income, nationality and housing tenure). The last block is the most demanding test, because nothing in the prediction forces its distribution.

\begin{table}[t]
\centering
\caption{Design of the two studies.}
\label{tab:design}
\small
\begin{tabularx}{\textwidth}{@{}p{3.0cm}XX@{}}
\toprule
 & DeepMimic prediction & CIS study 3575 \\
\midrule
Population & Synthetic population representing residents aged 16+ & Residents in Spain aged 16+ \\
Units & \nSynth{} LLM-conditioned synthetic individuals & \nCIS{} human respondents \\
Data collection & Simulation over a variable DAG; repeated interrogation; ensemble re-runs & CATI, dual frame, 24--29 July 2026 \\
Information used & Official statistics for basic margins; no CIS 3575 information & Fieldwork \\
Weighting & Platform weight & Official CIS weight, used as published \\
Kish effective $n$ & \neffSynth & \neffCIS \\
\bottomrule
\end{tabularx}
\end{table}

\section{Methods}

\subsection{Harmonization}

Both files were recoded to identical categories and analysed with their own weights; no weight was modified. ``Don't know'' and ``no answer'' are kept as categories. Count variables are grouped into common bands and education into nine levels. Questionnaire filters are respected: the number of income earners is compared among respondents who do not live alone, and respondents living alone are coded ``no'' in each living-arrangement item.

\subsection{Fidelity measures}

Let $p_i$ and $q_i$ denote the weighted shares of category $i$ in the CIS and in the prediction.

\paragraph{Mean overlap index.} Our headline measure is
\begin{equation}
O = 100\,\Big(1 - \frac{1}{J}\sum_{j=1}^{J} D_j\Big), \qquad D_j = \tfrac{1}{2}\sum_i |p_i - q_i|,
\end{equation}
where $D_j$ is Duncan's dissimilarity index of variable $j$ \citep{duncan1955}: the share of respondents that would have to change answer for the two distributions to coincide. $O$ is the share of a typical response distribution that prediction and survey have in common. As a reading convention, $D<5\%$ denotes very high similarity, $5$--$10\%$ high, $10$--$20\%$ moderate and $\ge20\%$ low.

\paragraph{Two-survey noise reference.} For each variable we draw 4,000 pairs of multinomial samples with the two studies' effective sizes from the pooled distribution and record the 95th percentile of $D$ (p95). The ratio $D_j/\text{p95}_j$ is below one when the prediction is as close to the CIS as a second probability sample of that size typically would be. The reference accounts for sampling error only; real surveys also differ through mode, frame and fieldwork effects, so it is a demanding benchmark.

\paragraph{Complementary measures.} For each variable we report the Hellinger distance, the bias-corrected Cram\'er's $V$ of a homogeneity test with Kish effective sizes \citep{kish1965,bergsma2013}, the largest absolute category difference, and the share of categories whose predicted value lies inside the CIS 95\% confidence interval. Across all categories we report the correlation, mean absolute error (MAE) and root mean squared error of shares and the share of categories within one, two and five points. Finally, we check whether the prediction identifies the most frequent answer of each variable (modal agreement) and the ordering of its categories (Spearman rank correlation, for variables with three or more categories).

\section{Results}

\subsection{Overall fidelity}

Table~\ref{tab:summary} summarizes the comparison. The mean overlap index is \overlap\%: in a typical question, the prediction allocates respondents across answers exactly as the CIS does except for \meanD\% of them. Of the \nVars{} variables, \nVeryHigh{} reach very high similarity and the remaining one high similarity; none is moderate or low. The largest dissimilarity is \maxD\%, and every bias-corrected Cram\'er's $V$ is at most \maxV, conventionally a negligible effect size \citep{cohen1988}.

\begin{table}[t]
\centering
\caption{Summary of fidelity by block. Overlap: mean overlap index; Within noise: variables with $D\le$ p95; $r$: correlation of category shares; MAE: mean absolute error (pp); $\le$2 pp: share of categories within two percentage points; In CI: share of categories inside the CIS 95\% confidence interval.}
\label{tab:summary}
\resizebox{\textwidth}{!}{%
\begin{tabular}{@{}lrrrrrrrr@{}}
\toprule
Block & Vars & Cats & Overlap (\%) & Within noise & $r$ & MAE & $\le$2 pp (\%) & In CI (\%) \\
\midrule
Household economy & 4 & 25 & 96.8 & 2/4 & 0.9956 & 1.03 & 88 & 68 \\
Calibration sociodemographics & 4 & 32 & 97.7 & 2/4 & 0.9985 & 0.56 & 94 & 81 \\
Non-calibrated sociodemographics & 14 & 67 & 98.6 & 11/14 & 0.9995 & 0.57 & 99 & 75 \\
\midrule
\textbf{All variables} & 22 & 124 & 98.1 & 15/22 & 0.9990 & 0.66 & 95 & 75 \\
\bottomrule
\end{tabular}}
\end{table}

\begin{figure}[t]
\centering
\includegraphics[width=0.62\textwidth]{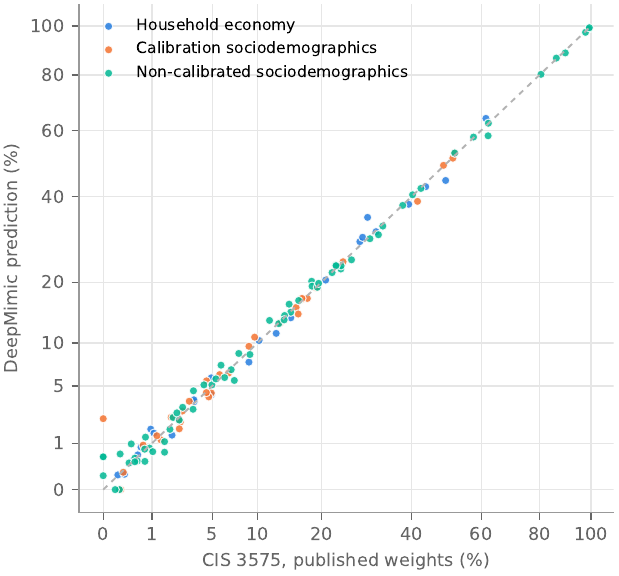}
\caption{Predicted (vertical) versus observed (horizontal) share of each of the \nCats{} response categories. Square-root axes; the dashed line marks equality.}
\label{fig:scatter}
\end{figure}

At the level of individual answers, the correlation between predicted and observed shares across the \nCats{} categories is \rAll{} (Figure~\ref{fig:scatter}). The mean absolute error is \maeAll{} percentage points, the root mean squared error \rmseAll{} and the median absolute error \medAbs; \withinOne\% of categories are within one point of the CIS value, \withinTwo\% within two and \withinFive\% within five. The prediction identifies the most frequent answer in all \nModal{} variables, and the mean Spearman correlation between the orderings of categories is \meanRho.

\begin{figure}[t]
\centering
\includegraphics[width=\textwidth]{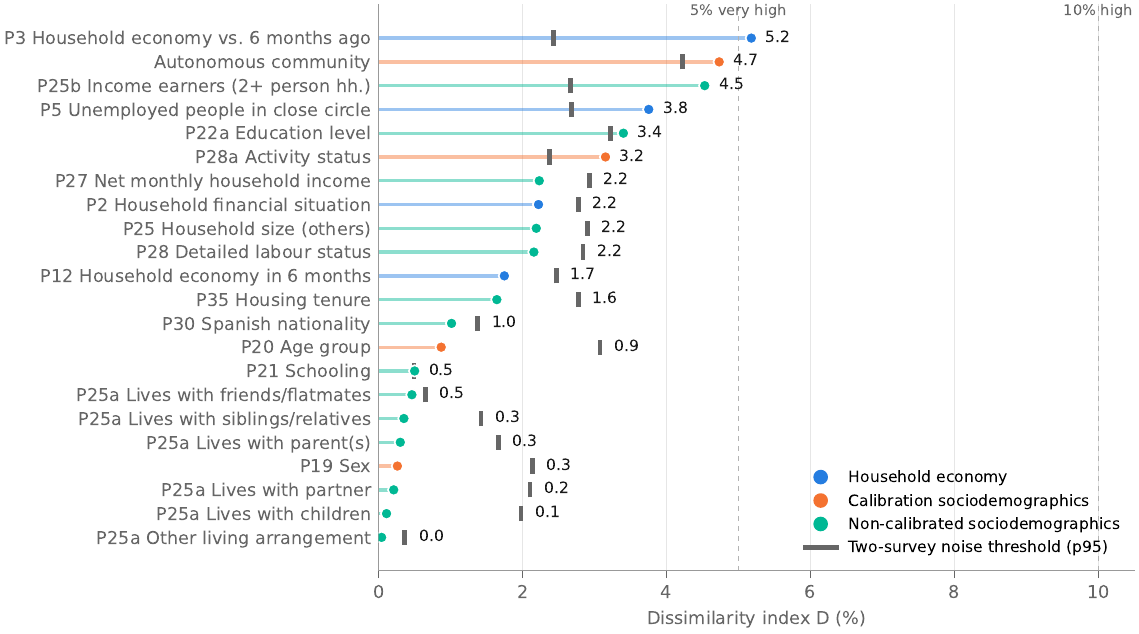}
\caption{Dissimilarity index between the predicted and the CIS distribution of each variable. Dots: observed $D$; grey ticks: 95th percentile of $D$ between two probability samples of the same effective sizes.}
\label{fig:dissim}
\end{figure}

Measured against the two-survey noise reference, \nNoise{} of the \nVars{} variables are as close to the CIS as a second probability sample of the same size would be, and the mean ratio $D/\text{p95}$ is \noiseRatioMean{} (Figure~\ref{fig:dissim}, Table~\ref{tab:stats}). In the non-calibrated sociodemographics, \nNoiseFree{} of \nFree{} variables meet this standard.

\begin{table}[p]
\centering
\caption{Fidelity statistics by variable. $k$: categories; $D$: dissimilarity index; p95: two-survey noise threshold; $D$/p95: noise ratio; $H$: Hellinger distance; $V$: bias-corrected Cram\'er's $V$; Max: largest absolute category difference (pp); In CI: share of categories inside the CIS 95\% confidence interval.}
\label{tab:stats}
\resizebox{\textwidth}{!}{%
\begin{tabular}{@{}lrrrrrrrr@{}}
\toprule
Variable & $k$ & $D$ (\%) & p95 (\%) & $D$/p95 & $H$ & $V$ & Max (pp) & In CI (\%) \\
\midrule
\multicolumn{9}{l}{\textit{Household economy}}\\
P2 Household financial situation & 7 & 2.2 & 2.8 & 0.80 & 0.023 & 0.014 & 1.2 & 86 \\
P3 Household economy vs. 6 months ago & 5 & 5.2 & 2.4 & 2.13 & 0.041 & 0.042 & 5.1 & 60 \\
P5 Unemployed people in close circle & 8 & 3.8 & 2.7 & 1.40 & 0.039 & 0.037 & 2.6 & 50 \\
P12 Household economy in 6 months & 5 & 1.7 & 2.5 & 0.71 & 0.019 & 0.012 & 1.3 & 80 \\
\midrule
\multicolumn{9}{l}{\textit{Calibration sociodemographics}}\\
P19 Sex & 2 & 0.3 & 2.1 & 0.12 & 0.002 & 0.000 & 0.3 & 100 \\
P20 Age group & 7 & 0.9 & 3.1 & 0.28 & 0.012 & 0.000 & 0.6 & 100 \\
P28a Activity status & 4 & 3.2 & 2.4 & 1.33 & 0.110 & 0.068 & 2.9 & 50 \\
Autonomous community & 19 & 4.7 & 4.2 & 1.12 & 0.049 & 0.044 & 1.6 & 79 \\
\midrule
\multicolumn{9}{l}{\textit{Non-calibrated sociodemographics}}\\
P28 Detailed labour status & 9 & 2.2 & 2.8 & 0.76 & 0.030 & 0.011 & 1.1 & 78 \\
P21 Schooling & 4 & 0.5 & 0.5 & 1.01 & 0.055 & 0.041 & 0.5 & 75 \\
P22a Education level & 9 & 3.4 & 3.2 & 1.06 & 0.053 & 0.055 & 1.7 & 56 \\
P25 Household size (others) & 7 & 2.2 & 2.9 & 0.75 & 0.039 & 0.031 & 1.6 & 71 \\
P25b Income earners (2+ person hh.) & 7 & 4.5 & 2.7 & 1.70 & 0.041 & 0.041 & 4.0 & 43 \\
P27 Net monthly household income & 7 & 2.2 & 2.9 & 0.76 & 0.022 & 0.014 & 1.3 & 86 \\
P30 Spanish nationality & 4 & 1.0 & 1.4 & 0.74 & 0.051 & 0.029 & 1.0 & 75 \\
P35 Housing tenure & 8 & 1.6 & 2.8 & 0.59 & 0.028 & 0.023 & 1.4 & 75 \\
P25a Lives with partner & 2 & 0.2 & 2.1 & 0.10 & 0.001 & 0.000 & 0.2 & 100 \\
P25a Lives with children & 2 & 0.1 & 2.0 & 0.06 & 0.001 & 0.000 & 0.1 & 100 \\
P25a Lives with parent(s) & 2 & 0.3 & 1.7 & 0.18 & 0.003 & 0.000 & 0.3 & 100 \\
P25a Lives with siblings/relatives & 2 & 0.3 & 1.4 & 0.25 & 0.004 & 0.000 & 0.3 & 100 \\
P25a Lives with friends/flatmates & 2 & 0.5 & 0.6 & 0.71 & 0.010 & 0.008 & 0.5 & 100 \\
P25a Other living arrangement & 2 & 0.0 & 0.4 & 0.11 & 0.002 & 0.000 & 0.0 & 100 \\
\bottomrule
\end{tabular}}
\end{table}

\subsection{Household economy}

\begin{figure}[t]
\centering
\includegraphics[width=\textwidth]{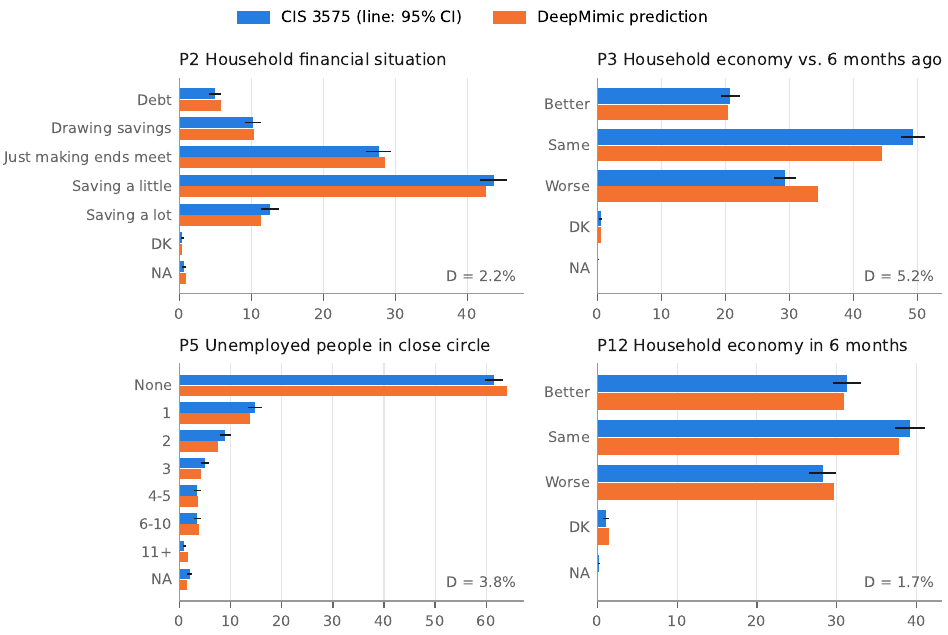}
\caption{Predicted and observed distributions of the household-economy items. Blue: CIS 3575 (official weight) with 95\% confidence interval; orange: DeepMimic prediction. $D$: dissimilarity index.}
\label{fig:hh}
\end{figure}

The prediction reproduces how Spanish households describe their own finances (Figure~\ref{fig:hh}). In the CIS, \saveCis\% of respondents say their household saves a little or a lot, and \justCis\% that it just makes ends meet; the prediction gives \saveSyn\% and \justSyn\% (P2, $D=\DPTwo\%$). Expectations for the household over the next six months are reproduced almost exactly (P12, $D=\DPTwelve\%$): \hhBetterSyn\% expect an improvement in the prediction and \hhBetterCis\% in the survey. The retrospective item (P3, $D=\DPThree\%$) is the only variable of the study in the ``high'' rather than ``very high'' band; the prediction places slightly more households in the ``worse than six months ago'' category (\PThreeWorseSyn\% against \PThreeWorseCis\%).

\subsection{The sociodemographic profile of the population}

\begin{figure}[t]
\centering
\includegraphics[width=\textwidth]{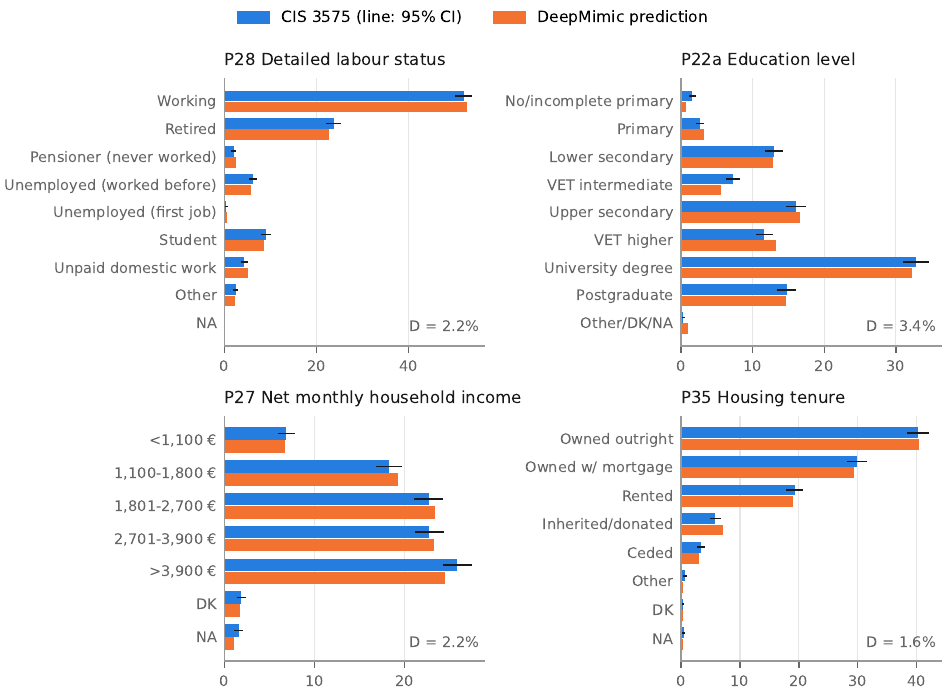}
\caption{Predicted and observed distributions of four non-calibrated sociodemographic variables. Blue: CIS 3575 with 95\% confidence interval; orange: DeepMimic prediction.}
\label{fig:free}
\end{figure}

The \nFree{} non-calibrated sociodemographic variables are where the prediction is most remarkable: they reach an overlap of \overlapFree\%, a correlation above 0.999 and \withinTwoFree\% of categories within two points, although none of them is imposed on the synthetic population (Figure~\ref{fig:free}). The share of respondents with university or postgraduate education is \univSyn\% in the prediction and \univCis\% in the CIS; the share of tenants \rentSyn\% and \rentCis\%; of homeowners with a mortgage \mortSyn\% and \mortCis\%; of retirees \retSyn\% and \retCis\%; of people living alone \aloneSyn\% and \aloneCis\%; and of households in the lowest income band \incLowSyn\% and \incLowCis\%. Reproducing education, income, labour status, housing and household composition jointly from biographical generation is precisely the capability that makes a synthetic population usable as a research instrument.

\section{Discussion}

Without access to any information from the survey it was asked to predict, DeepMimic reproduced the distribution of answers of a national probability survey with a mean overlap of \overlap\%, a correlation of \rAll{} across \nCats{} response categories and a typical error well under one percentage point. Every variable reached high or very high similarity, and the most frequent answer was identified in every case.

Three features make these results relevant for social research. First, they are out-of-sample: the agreement was not obtained by fitting the benchmark. Second, they extend beyond the variables that synthetic populations are usually calibrated to: education, income, housing, labour status and household composition are generated, not imposed, and are reproduced with the highest fidelity of the study. Third, the benchmark is used exactly as published, so the comparison involves no discretionary correction of the reference.

The exclusion of questions on national conditions is a property of the benchmark, not of the method. When a survey's sample departs from the political composition of the electorate by ten points of recalled vote, its estimates of partisan-conditioned opinions inherit that departure, and no comparison against them can isolate the accuracy of a prediction. Restricting the comparison to household and sociodemographic variables yields a clean measure of predictive fidelity.

For practitioners, a synthetic population with this level of fidelity offers a way to obtain survey-quality distributions in hours rather than weeks, to pre-test questionnaires, to explore scenarios and to study populations that are costly to reach. Natural next steps are the replication of this prediction over successive survey waves, with each synthetic sample archived before the survey results are released, and the extension of the comparison to other questionnaires and countries.

\section{Conclusion}

DeepMimic's synthetic estimation procedure can be used to estimate the results of the CIS survey accurately. Without using any information from the survey, and comparing against the CIS as published, the prediction shares on average \overlap\% of each response distribution, places \withinTwo\% of category shares within two percentage points, reaches very high similarity in \nVeryHigh{} of \nVars{} variables and identifies the most frequent answer in all of them. These results establish synthetic sociology as a powerful and reliable technique for social research.

\section*{Competing interests}
Both authors are employed by DeepMimic (J.L.F.\ as Chief Executive Officer and V.L.\ as Chief Product Officer), the company that developed the platform evaluated in this paper. All statistics are standard, are reported for every compared variable, and are accompanied by sampling-noise references.

\section*{Data and code availability}
The CIS microdata, questionnaire and technical sheet of study 3575 are distributed by the Centro de Investigaciones Sociol\'ogicas. The synthetic sample and the harmonization and analysis code are available from the authors upon request.

\appendix
\section{Distributions of the remaining variables}

\begin{figure}[p]
\centering
\includegraphics[width=\textwidth,height=0.82\textheight,keepaspectratio]{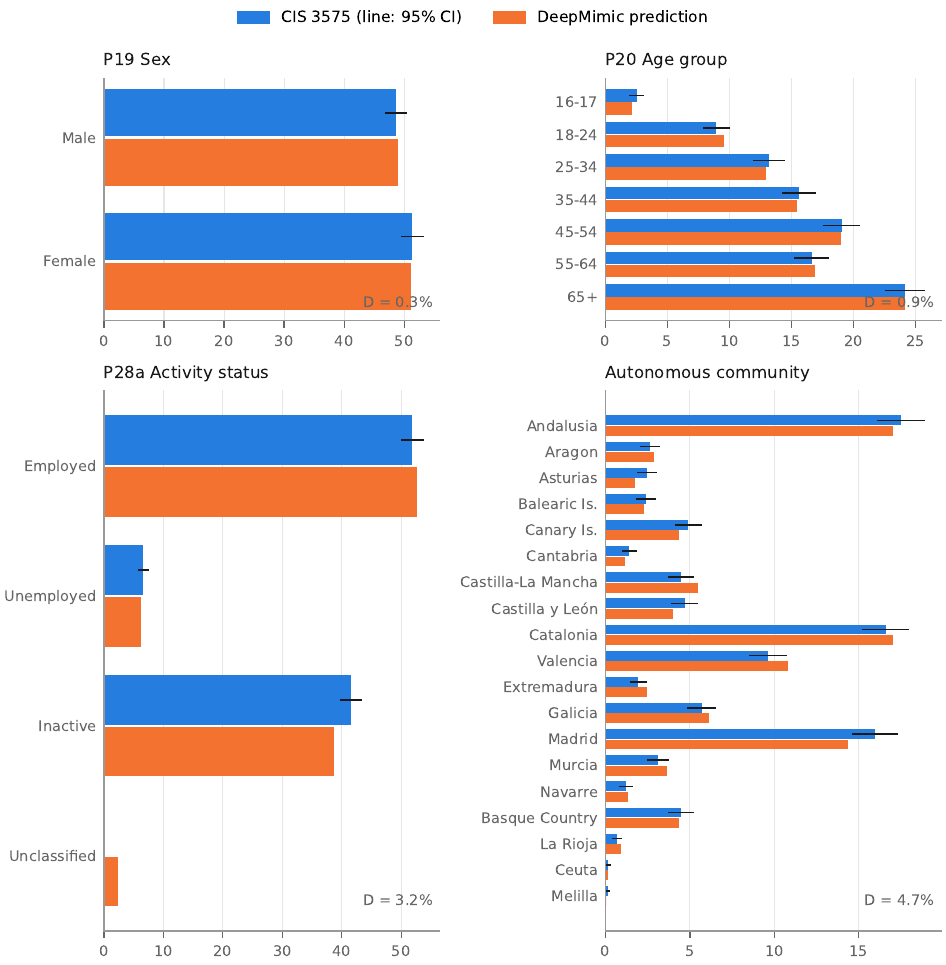}
\caption{Calibration sociodemographics. Blue: CIS 3575 with 95\% confidence interval; orange: DeepMimic prediction.}
\end{figure}

\begin{figure}[p]
\centering
\includegraphics[width=\textwidth,height=0.82\textheight,keepaspectratio]{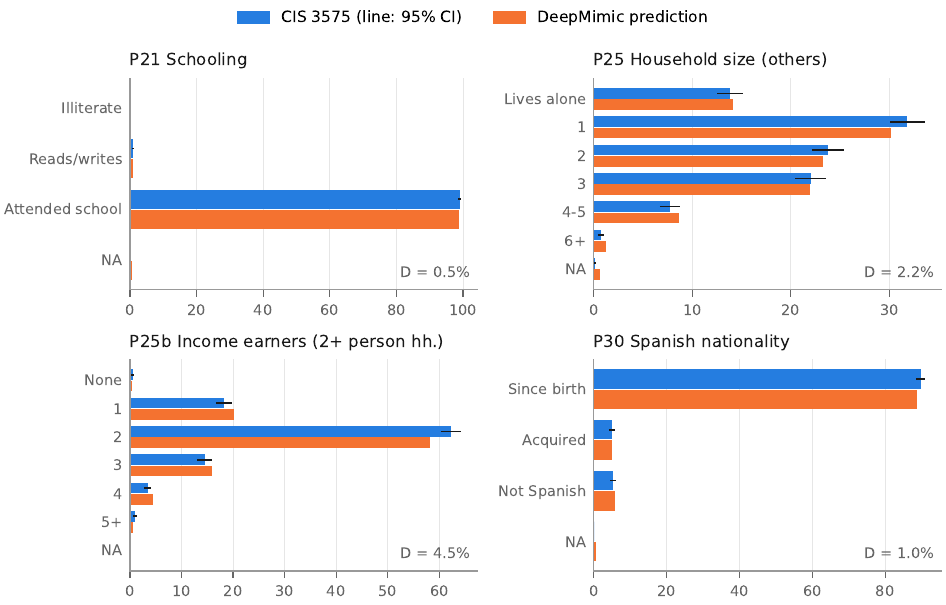}
\caption{Non-calibrated sociodemographics: schooling, household size, income earners and nationality.}
\end{figure}

\begin{figure}[p]
\centering
\includegraphics[width=\textwidth,height=0.82\textheight,keepaspectratio]{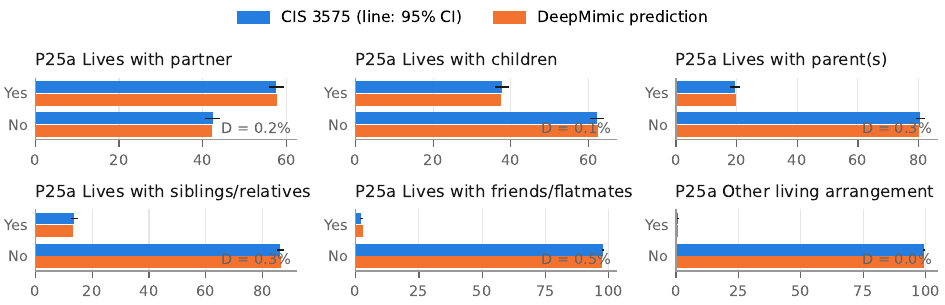}
\caption{Non-calibrated sociodemographics: living arrangements.}
\end{figure}

\end{document}